# A wicked socio-technical problem: Compassionate AI in education. Design propositions for multi-agent systems and field evidence on students’ expectations of compassionate AI

Peer-Benedikt Degen[a], Marit Kastaun[b] & Matthias Söllner[c]

a: Department of Empirical Educational Research, Institute of Educational Science, Faculty of HumanSciences, University of Kassel, Nora-Platiel-Straße 1, 34127, Kassel, Germany b: Department of Didactics of Biology, Institute of Biology, Institute of Mathematics and Natural Sciences, University of Kassel, Heinrich-Plett-Straße 40, 34132, Kassel, Germany c: Department of Economics, Business Informatics and Systems Development, Institute of Business Administration, Pfannkuchstraße 1, 34121 Kassel, Germany

## Author note

Peer-Benedikt Degen https://orcid.org/0000-0002-4330-0893

Marit Kastaun https://orcid.org/0000-0001-9122-0815

Matthias Söllner https://orcid.org/0000-0002-1347-8252

We have no known conflict of interest to disclose. Correspondence concerning this pre-print should be addressed to Degen@uni-kassel.de

## CRediT author statement

**Peer-Benedikt Degen:** Conceptualization, Methodology, Investigation, Visualization, Data curation, Formal analysis, Writing - Original Draft. **Marit Kastaun:** Methodology, formal analysis, Writing - Review & Editing **Matthias Söllner:** Writing - Review & Editing

# Abstract

The increasing integration of AI into education raises normative questions about how systems should respond to learners’ uncertainty, struggle, and vulnerability. We examine compassionate AI not as an interactional style to maximise, but as a wicked sociotechnical design problem involving competing pedagogical demands. Focusing on education as a high-stakes domain marked by asymmetrical authority and a duty of care, we ask how compassion should be defined, bounded, and governed in AI-enabled learning systems.

Conceptually, we distinguish compassion from empathy, sympathy, and care, defining it as a situational, action-oriented response to perceived vulnerability that is conditional and bounded rather than affective resonance or sustained relational commitment. Empirically, we draw on qualitative data from university students’ expectations of compassionate AI. Learners expressed context-sensitive judgments: compassionate behaviour was considered appropriate in situations of uncertainty or emotional strain, but undesirable in routine, task-oriented, or efficiency-driven contexts. These findings highlight risks of over-intervention, emotional overreach, and reduced epistemic agency when compassion is applied indiscriminately.

We therefore conceptualise compassion as a designable and governable system property and propose a vulnerability-aware, multi-agent framework based on selective rather than continuous affective responsiveness. A compassion-restraint gate conditions intervention on contextual cues and pedagogical goals. The paper reframes compassionate AI as a problem of interactional judgment and restraint, offering design principles for balancing efficiency, learner autonomy, and human-centred values in education and other high-stakes domains.

# 1. Introduction

Compassion is a foundational principle in education because it foregrounds the relational and affective labour through which teaching and learning become possible. In humanising perspectives on schooling, compassion is commonly defined as recognising another person’s distress coupled with a response intended to alleviate it (Bischof-Köhler, 2009; Jazaieri, 2018; Nussbaum, 1996), and it is understood as cultivable through practices, tools, and supportive communities that help educators remain present to students’ needs (Potvin et al., 2021). A growing empirical stream further suggests that exercising compassion is consequential for educational work outcomes. On the one hand, compassion experienced within school staff relationships has been associated with higher teacher vigour, stronger organisational commitment, and greater job satisfaction (Eldor & Shoshani, 2016). On the other hand, sustained compassionate engagement, particularly in contexts characterised by high emotional demand and repeated exposure to student distress, can increase teachers’ vulnerability to compassion fatigue (Oberg et al., 2024; O’Toole & Dobuwitsch, 2022; Stamm, 2002; Wink et al., 2021), understood as strain arising from prolonged exposure to others’ suffering and closely linked to burnout and secondary traumatic stress (Figley, 2002) and underscoring the ambivalent nature of compassion as both a psychological resource and a potential occupational risk.

From an educational perspective, and supporting an under-represented strand in IS research (Chatterjee et al, 2021; Raman & McClelland, 2019; Worline & Dutton, 2017), compassion is not merely a personal disposition but a *necessary* socio-relational resource that supports stakeholders‘ wellbeing and enables the sustained enactment of care across everyday interactions and professional contexts. Education constitutes an emotionally complex and high-stakes sociotechnical system in which instructional goals are inseparable from relationships, identity formation, and practices of care. Teaching and learning unfold not only through curricular content and assessment structures, but through sustained interpersonal interaction in contexts marked by vulnerability, asymmetrical authority, and normative expectations of responsibility (Jennings & Greenberg, 2009; Hargreaves, 2000; Noddings, 2015). In everyday practice, educators continuously engage in emotional sense making: they read affective cues, anticipate and interpret distress, and regulate their own emotional responses in ways intended to preserve learners’ emotional wellbeing while sustaining academic engagement (Sutton et al., 2009; Frenzel et al., 2016). These affective-relational demands are constitutive of what counts as competent and ethical educational practice (Edwards, 2010; Pianta, 2025). Empirical research substantiates the centrality of relational processes for both academic and psychological outcomes. Meta-analytic evidence and reviews demonstrates that supportive teacher-student relationships are robustly associated with student engagement, motivation, and well-being across educational levels (Roorda et al., 2011; Wentzel, 2012).

Yet despite compassion’s centrality in educational praxis, it remains weakly represented in the design of many contemporary AI systems used in teaching and learning. Reviews of AI-based support in higher education show that adoption is often driven by goals such as increasing competencies and skills, foregrounding instrumental outcomes such as cognitive performance and learning effectiveness (Holmes et al, 2019; Li et al., 2025; Ma et al., 2025; Ng et al., 2023; Torres-Gastelú et al., 2024).

From an Information Systems (IS) perspective, this gap reflects a broader socio-technical misalignment: current AI designs insufficiently account for stakeholder vulnerability, emotional risk, and the relational dynamics that shape AI adoption in high-stakes environments. IS research has repeatedly shown that digital technologies are not neutral tools but active participants in organising processes, shaping how work is performed, how decisions are made, and how accountability is distributed (Orlikowski 2007; Faraj et al. 2018). Algorithmic and AI-based systems, in particular, have been shown to restructure professional judgement, redistribute authority, and alter interactional norms, often in ways that remain opaque to users and institutions alike (Lebovitz et al. 2021; Kellogg et al. 2020).

While education operates as an emotionally complex and relationally structured system, dominant educational AI systems remain largely optimised for efficiency[1] and cognitive performance, reflecting broader platform and analytics logics rather than the affective-relational demands of schooling

[1] On the difference between efficiency and effectiveness in education: Efficiency refers to 'doing things right', while effectiveness relates to 'doing the right things' (Drucker, 1967 in Johnes et al., 2017, p. 332)

(Zawacki-Richter et al. 2019). As generative AI systems increasingly participate in pedagogical interaction, risks are exacerbated, as educational contexts are characterised by vulnerability (Blum et al., 2002), power asymmetries (Hegseth, 2024), and high moral stakes (Goodman & Lesnick, 2001). Moreover, this misalignment becomes more pronounced as AI systems increasingly move from background analytics to direct human-AI-interaction (Rai et al. 2019). Generative AI systems now participate directly in pedagogical exchanges as tutors, feedback providers, and conversational partners. In doing so, they encroach upon interactional spaces that have historically been governed by professional norms, institutional safeguards, and ethical obligations (Lieberman, 2009; Sachs, 2003; Schwimmer & Maxwell, 2017). In education, where authority relations are asymmetric (Buzzelli & Johnston, 2001; Pace & Hemmings, 2007; Steutel & Spiecker, 2000) and the duty of care is central, these shifts are particularly consequential.

Recent advances in generative AI further amplify these concerns by enabling the large-scale simulation of emotionally attuned interaction (Amin & Schuller, 2024; Wang et al., 2025). Large language models can generate language that signals understanding, validation, and concern, thereby reproducing surface markers of empathy and support. However, research in AI ethics and human-computer interaction cautions that emotionally expressive AI systems introduce distinct risks (Stark & Hoey, 2021; Roemmich et al., 2023). Editorial and empirical work highlights the potential for emotional over-reliance, boundary confusion, and manipulation, especially when users attribute understanding or moral agency to systems that lack the capacity for responsibility or care (Nature Machine Intelligence 2025; Chevrier, 2025; Langer et al. 2021; Freitas et al. 2024). These risks are not restricted to edge cases but can emerge as systemic properties of design choices that optimise for engagement and user satisfaction. Moreover, the introduction of increasingly autonomously acting AI agents into educational settings could increase these socio-technical tension.

This tension is reflects a broader pattern in the design and deployment of AI systems across organisational domains, where technical optimisation logics often outpace attention to social roles, institutional responsibilities, and moral consequences (Benbya et al. 2020, 2021; Berente et al. 2021). IS scholarship on responsible and compassionate AI has begun to explicitly foreground these issues.

Recent work argues that AI systems operating in socially sensitive domains must be designed with explicit attention to stakeholder vulnerability, emotional risk, and the distribution of responsibility across human and machine actors (Ciriello et al. 2025; Degen & Asanov, 2025; Raman & McClelland 2019). Importantly, this literature emphasises that emulated empathy-AI-generated signals of care or understanding may be particularly problematic when decoupled from institutional mechanisms for escalation, oversight, and accountability.

Motivated by the growing presence of AI systems in emotionally complex educational settings and the socio-technical misalignments identified above, this paper examines compassionate AI as a concrete Information Systems design challenge. We investigate how compassion is understood, bounded, and contested in educational contexts, and what this implies for the design of AI-enabled educational information systems. Specifically, the paper is guided by the following research questions:

**RQ1:** How is compassion understood in the educational domain, and how does it relate to neighbouring concepts such as empathy and care?

**RQ2:** How do learners articulate expectations, boundaries, and reservations regarding compassionate interaction with AI systems in educational contexts?

**RQ3:** What theoretical design considerations follow from these conceptual distinctions and learner perceptions for guiding the development of compassionate AI-enabled educational information systems?

In addressing these questions, the paper contributes in three ways: First, we reconceptualise compassionate AI as a *wicked* sociotechnical design problem, shifting the focus from affective expressiveness to normative trade-offs and governance. Second, drawing on conceptual analysis and empirical evidence from a survey of university students, we demonstrate that compassion in human–AI interaction is experienced as context-dependent, situationally bounded, and *explicitly* unwanted in many task-oriented scenarios. These findings challenge assumptions that more emotionally attuned AI interaction is inherently beneficial. Third, we present compassion as a designable and governable system property and propose a vulnerability-aware, multi-agent system framework that operationalises compassion through distributed roles rather than monolithic interactional design. Central to this framework is a compassion-restraint gate: a design principle that conditions compassionate responses on contextual cues and pedagogical goals, thereby preventing over-intervention and emotional overreach.

The prior observations suggest that advancing compassionate AI in education demands conceptual clarity about what compassion entails in socio-technical systems, how it differs from adjacent constructs, and why these distinctions matter when AI systems engage learners in affectively charged educational contexts. Accordingly, we begin by establishing a conceptual foundation that disentangles compassion, empathy, sympathy, and care as analytically distinct yet interrelated constructs, and examine their implications for educational AI. Building on this conceptual clarification, we then present findings from a survey of university students that probes how these constructs are implicitly and explicitly mobilised in expectations toward generative AI systems. Rather than treating “compassion” as a monolithic design feature, the survey differentiates between desired interactional qualities (e.g. critical, rational, calming, or appreciative conversational styles), situational appropriateness (contexts in which compassionate interaction is perceived as helpful or unnecessary), and ontological beliefs about whether chatbots can meaningfully engage in compassionate interaction at all. By combining open-ended reflections with structured response formats, the survey captures both students’ normative expectations regarding conversational conduct and their contextual judgments about when, why, and for whom compassionate AI interaction is considered legitimate.

## 2. Compassion, empathy, sympathy and care: Conceptual distinctions

Although compassion is often treated as a self-evident or intuitively shared concept, decades of psychological, educational, and organisational research suggest that it is widely misunderstood and frequently conflated with related but distinct constructs (Jazaieri, 2018). In both everyday discourse and scholarly work, three dominant strands can be identified in which compassion is conflated with empathy, sympathy, and care. While these constructs are closely related, they differ systematically in their cognitive focus (e.g. understanding versus appraisal), affective orientation (e.g. resonance versus concern), and in their motivational and action-related implications. Accordingly, instead of restating established definitions of compassion, and addressing RQ1, we adopt a boundary-setting approach, clarifying the concept by specifying what compassion is not and how it diverges from closely related constructs.

## 2.1. Empathy: Affective resonance without obligation to act

Empathy itself is a conceptually heterogeneous and contested construct. A comprehensive review by Cuff et al. (2014) identified 43 distinct definitions of empathy across disciplinary traditions, underscoring the absence of a unified theoretical account. Despite this heterogeneity, most contemporary definitions converge on the idea that empathy primarily involves affective resonance and/or cognitive perspective-taking, that is, perceiving, understanding, or sharing another person’s emotional state, without necessarily entailing an intention or obligation to intervene (ibid).

Across psychological and educational research, it is typically conceptualised as involving cognitive perspective-taking and, in some accounts, affective resonance with another’s experience (Bischof-Köhler, 2009; Singer & Klimecki, 2014). Precisely because of this focus on emotional understanding, empathy is frequently treated as synonymous with compassion in both scholarly and everyday discourse. However, as several authors emphasise, empathy constitutes rather a *precondition* for prosocial responding rather than a sufficient basis for it (Bischof-Köhler, 2009; Jazaieri, 2018). An individual may accurately perceive and even vicariously experience another’s suffering without any corresponding intention to alleviate it.

This conceptual ambiguity is not merely a contemporary problem but is rooted in the historical development of the term itself. The notion of *Einfühlung* emerged in eight- and nineteenth-century German philosophy, by Herder (1774) and later by Lotze (1858) framed *Einfühlung* as a mode of experiential access to the other, a way of encountering alterity from within (Körner, 1998). When Edward B. Titchener introduced the English term empathy in 1909, he did so as a translation of Einfühlung*, deliberately drawing on Greek roots to transport its experiential meaning, rather than to invoke any action-oriented or moral dimension (ibid.). As a result, empathy entered psychological discourse primarily as a perceptual–affective capacity, not as a motivational or ethical stance. This historical lineage helps explain why empathy has remained conceptually unstable and why, on its own, it does not specify a commitment to act upon another’s suffering.

The distinction between empathy and compassion is increasingly salient beyond education, particularly in research on human-AI interaction. Recent work cautions that AI systems can at best simulate empathetic speech, that is, the linguistic imitation of perspective-taking and emotional recognition, without possessing the experiential or motivational grounding associated with compassion (Ciriello et al., 2025). When empathic language is treated as equivalent to compassionate response, this risks overstating what socio-technical systems can meaningfully provide, while obscuring the normative expectations placed upon them. Clarifying empathy as an affective-cognitive capacity rather than an action-oriented stance is therefore a necessary step for compassionate AI design.

## 2.2. Sympathy: concern without situated understanding or agency

Sympathy is often positioned close to empathy in both historical (Wispé, 1986) and contemporary accounts (Yavuz et al., 2024). Historically, sympathy served as an umbrella term for what is now more precisely differentiated as empathy, particularly in mid-twentieth-century psychological literature (Jazaieri, 2018). In its more restricted contemporary usage, sympathy refers to an affective response of concern or sorrow for another person’s misfortune, without necessarily sharing the same emotional state (Eisenberg, 1989). In this sense, sympathy involves *feeling for* rather than *feeling with* another. Interestingly, Adam Smith, mainly known for his contributions to the field of economics, conceptualised sympathy as arising from an imaginative process through which an observer “changes places in fancy” (1759, p. 3) with the sufferer. Because individuals lack immediate access to others’ inner experiences, Smith argued, sympathy depends on imagining what one would feel oneself in the other’s situation. Importantly, for Smith, sympathy could be elicited not only by suffering but by any passion (e.g. joy, gratitude, resentment) highlighting its breadth as a general mechanism of social attunement rather than a response specifically oriented toward alleviating distress.

While sympathy introduces an evaluative orientation toward another’s suffering, it remains limited in two important respects: First, it does not require an accurate or situated understanding of the other’s experience as expressions of sympathy may rely on generalized assumptions rather than contextualised sense-making. Second, sympathy does not inherently entail a commitment to action. As Solomon (1998) observes in his analysis of moral psychology of business, sympathy has often functioned as a vague register of approval or benevolence, suffering from conceptual overextension and ambiguity. This vagueness makes it ill-suited as a guide for professional judgement in complex relational settings.

In educational practice, sympathetic responses may manifest as expressions of concern or reassurance, yet remain detached from pedagogical or institutional action. For example, acknowledging a student’s distress without adjusting instructional support, assessment practices, or learning conditions may offer momentary validation but leave underlying sources of suffering unaddressed. Crucially, in educational contexts, sympathy is also frequently entangled with preferential judgement. As Rittelmeyer (2000) argues, when sympathy or antipathy guides evaluation, judgement becomes selective: students who are liked are more readily “taken into” the educator’s horizon of understanding, whereas those experienced as irritating or unsympathetic are tacitly excluded. In both cases, sympathy distorts professional judgement by anchoring it in affective preference rather than in a reflective engagement with the learner’s situation.

Compassion, by contrast, presupposes a stronger linkage between recognition and response and is not grounded in liking, emotional affinity, or preferential judgement. It presupposes a stronger linkage between recognition and response, orienting action toward alleviating suffering irrespective of whether the affected individual is experienced as sympathetic or aversive. From a socio-technical perspective, this distinction also matters for IS research: systems that generate sympathetic language risk performing moral concern without enabling or supporting meaningful intervention, thereby creating a form of affective signalling that is normatively thin. Moreover, inherent biases in AI-systems shaped by training data, that are be in line with the preferential aspect of sympathy in the school context, might be reflected in the answer pattern.

## 2.3. Care: Relational commitment without necessarily targeting suffering

Care occupies a distinct position in educational theory and practice, often functioning as a broader normative framework rather than a discrete psychological construct. Within pedagogical and organisational research, compassion is frequently subsumed under the language of care, caring relationships, or care ethics (Eldor & Shoshani, 2016; Shah et al., 2025). In these accounts, care emphasises attentiveness, relational responsibility, and sustained commitment to others’ needs. Particularly in schooling, care is often treated as a foundational orientation underpinning beneficial teacher-student relationships and professional identity (Noddings, 2015), whereas the evidence of care on student learning and development are mixed in the context of universities (Chory & Offstein, 2016).

However, several authors distinguish care from compassion, highlighting differences in their conceptual focus and normative orientation (Lavy & Naama-Ghanayim, 2020; Potvin et al., 2023). Care denotes an ongoing relational stance (Noddings, 1988) that may or may not be occasioned by suffering and entails “to do our very best for the objects of our care” (Noddings, 1995, p. 676). For example, one can care for students’ development, learning, or wellbeing in the absence of acute distress. Compassion, by contrast, is situationally anchored: it is elicited by the perception of suffering and directed toward its alleviation (Gilbert, 2019). As Rekus (2000) argues in the context of pedagogical theory, collapsing compassion into general care risks diluting its normative specificity and reducing it to a diffuse ethos of concern rather than a response to concrete vulnerability.

This distinction has important implications for educational AI and Information Systems design. In both areas, claims that AI systems “care” for users or learners have been criticised as conceptually misleading and ethically problematic (Ciriello et al., 2025; Williamson & Prybutok, 2024). While socio-technical systems may be designed to support caring practices, by facilitating communication, monitoring engagement, or enabling timely support they do not themselves occupy care relationships in the normative sense. Treating care as interchangeable with compassion thus risks obscuring where moral agency, responsibility, and action properly reside.

In summary, empathy involves understanding and affectively resonating with another’s emotional state without a need to act. Sympathy, in the Smithian sense, refers more broadly to social attunement without necessarily implying concern for alleviating suffering. Care, by contrast, emphasises relational responsibility and sustained commitment within ongoing relationships. Compassion occupies a more specific position among these constructs: it centres on the recognition of another’s suffering and uniquely entails a deliberate motivation to alleviate that suffering.

## 3. Field evidence on university students’ views on compassion in human–AI interaction

To complement the conceptual distinctions developed in Section 2, an exploratory empirical analysis of how university students themselves understand and evaluate compassion in human–AI interaction was conducted. While conceptual and normative clarity is essential for theorising compassionate AI, the meanings, expectations, and limits that users attribute to compassion play a crucial role in shaping how such systems are encountered in practice. In educational contexts in particular, students’ interpretations of compassionate interaction provide an important lens on how design intentions may align or conflict with educators goals. Accordingly, this section speaks directly to RQ2 by examining how students describe what constitutes compassionate interaction with AI systems, where they consider such interaction appropriate or unnecessary, and whether they regard AI systems as capable of meaningful compassion at all.

### 3.1. Methodological approach

The analysis draws on open-ended survey responses from 34 university students enrolled at a German university. The survey was administered as part of a preliminary study on students’ perceptions of compassionate interaction with generative AI systems. Participants responded to a series of open questions addressing (a) their understanding of compassionate interaction, (b) contexts in which compassionate AI support is perceived as desirable, (c) contexts in which it is considered unnecessary or inappropriate, and (d) whether chatbots can meaningfully be described as compassionate.

Responses were analysed using a qualitative content analysis following Kuckartz’s (2018) deductive–inductive procedure. In a first step, theory- and item-informed main categories were developed based on the conceptual distinctions introduced earlier in the paper (e.g., compassion, care, emotional support, task orientation). In a second step, these categories were inductively refined through close engagement with the empirical material, allowing subcategories to emerge from students’ own formulations. Coding was conducted at the level of meaning units to preserve interpretability beyond the immediate response context.

Given the modest sample size and exploratory character of the study, the findings should not be read as representative claims about student populations. Rather, they serve as analytically generative insights into how compassion in human–AI interaction is currently construed by students in higher education.

## 3.2. Results: How students conceptualise compassion in human–AI interaction

Across responses, students articulated a relatively coherent, yet internally differentiated, understanding of compassionate interaction with AI systems. Compassion was primarily described not as emotional closeness or simulated affect, but as a mode of interaction characterised by sensitivity, respect, and situational appropriateness. Students frequently emphasised being taken seriously, addressed in a non-judgemental manner, and supported without feeling patronised or emotionally manipulated. As one participant put it, compassionate interaction meant that “what I communicate is handled sensitively – that is, my statements and opinions are not put down” (98MP7, CompAI3). Similarly, another student defined compassion as “the interest of another person in taking my feelings into account in their responses” (05YD6, CompAI3). In this sense, compassion was framed less as warmth or reassurance and more as relational tact.

Importantly, students drew a clear distinction between contexts in which compassionate interaction was considered appropriate and those in which it was seen as unnecessary or even counterproductive. Compassionate responses were predominantly expected in situations involving uncertainty, emotional strain, or personal difficulty, such as moments of confusion during learning, experiences of stress, or reflection on personal concerns. For example, students highlighted the relevance of compassion “when helping with personal problems or possibly critical or sensitive emails” (98MP7, CompAI4), and especially for vulnerable users who might struggle to contextualise AI interactions, “for groups of people who are not able to assess that interacting with a chatbot is not comparable to a real person” (03MM5, CompAI4).

By contrast, for clearly bounded, factual, or efficiency-oriented tasks, students explicitly rejected the need for compassion, favouring concise and neutral responses. One respondent stated plainly that compassion was unnecessary “when answering factual questions [or] when creating lists” (98MP7, CompAI5), while another emphasised that “for academic questions, I do not need compassionate interaction” (05YD6, CompAI5). Tasks such as “yes–no questions, calculations, [and] rational questions” were explicitly positioned outside the scope of compassionate interaction (04KR7, CompAI5). This differentiation suggests that compassion is not understood as a general design feature, but as a context-sensitive interactional quality.

When asked whether chatbots can genuinely be compassionate, most students expressed qualified scepticism. While many acknowledged that AI systems can appear compassionate or behave as if they were compassionate, this was typically framed as simulation rather than authentic emotional capacity. For instance, one student noted that chatbots “can appear compassionate and give one that feeling” (98MP7, CompAI7[comment]), whereas another dismissed such behaviour as mere imitation, stating succinctly: “They merely imitate it” (05YD6, CompAI7[comment]). Others pointed to formulaic interaction patterns, observing that AI systems “can incorporate standard compassionate phrases, but [they do] not feel” (04KR7, CompAI7[comment]).

Notably, however, several respondents emphasised that functional usefulness does not depend on emotional authenticity. Even simulated compassion was considered acceptable, or even desirable, if it supported users without creating dependency or obscuring the system’s artificial nature. This perspective was captured clearly by one participant who argued that “ultimately, it does not matter whether one is communicating with an AI or with someone via WhatsApp, as long as the designs are adapted” (87RH5, CompAI7). All deducted categories can be found in Table A1 of the appendix.

Taken together, these findings point to a nuanced user perspective: students neither demand emotionally rich, human-like AI companions nor reject compassionate interaction outright. Instead, they articulate clear expectations regarding boundaries, proportionality, and purpose. Compassion is valued when it supports users in moments of vulnerability or uncertainty, but resisted when it interferes with autonomy, efficiency, or task-focused engagement.

## 3.3. Implications for educational compassionate multi-agent AI systems

These student perspectives underscore that compassion in human–AI interaction is not a uniformly positive attribute but a situationally contingent design choice. The empirical findings thus reinforce the conceptual distinction drawn earlier between compassion and care. Students do not expect AI systems to “care” for them in an ongoing relational sense, nor do they attribute moral agency to chatbots. Rather, they evaluate compassionate behaviour instrumentally, in relation to specific contexts and perceived needs.

Rather than converging on a stable preference for compassionate interaction, participants’ responses reveal mutually incompatible expectations that vary by task, emotional state, and perceived legitimacy of intervention, a pattern characteristic of wicked sociotechnical problems as will be laid out in the following chapter.

# 4. Compassionate AI as a (wicked) socio-technical design problem in education

In some socio-technical domains, compassionate system behaviour aligns well with outcome optimisation. For example demonstrating compassion in healthcare is solely connected to beneficial outcomes (Sinclair et al, 2016). However, unlike this domain, education is characterised by a structural tension between short-term user preferences and long-term pedagogical goals. Learners frequently seek rapid answers, clarity, and emotional reassurance, forms of support that reduce effort and uncertainty in the moment. Systematic reviews of AI-based chatbots in higher education show that adoption is often driven by precisely these affordances, including personalisation, instant feedback, and the creation of safe learning environments (Ma et al., 2025; Labadze et al, 2023).

However, in education long-term discomfort and uncertainty are often functional rather than pathological and might support long-term pedagogical goals. Empirical work on productive failure, desirable difficulties, and cognitive activation shows that premature support and excessive guidance can short-circuit learning processes by externalising problem-solving and diminishing learners’ epistemic agency (Bjork & Bjork, 2011; Kapur, 2016). Recent empirical work and and reviews on the use of generative AI in education similarly cautions against over-reliance on AI support, linking premature assistance to de-skilling (Shukla et al., 2025) diminished critical thinking (Bauer et al., 2025), creativity, and self-regulation (Buçinca et al., 2021; Li et al., 2025). Moreoever, AI systems optimised for engagement and affective reassurance may inadvertently reproduce dynamics observed in AI companion systems, where emotionally validating or comforting responses increase short-term engagement while posing longer-term risks to autonomy, dependency, and user welfare (Bastani et al., 2024; De Freitas et al., 2025). Compassionate responses that are overly helpful or emotionally soothing may therefore inadvertently undermine learning by removing precisely those conditions that foster deep understanding and transfer.

Addressing this challenge speaks directly to RQ3. Building on the conceptual distinctions developed in Section 2 and the learner articulations examined in Section 3, the following analysis reframes compassionate educational AI as a *wicked* socio-technical problem, in the sense articulated by Johnston & Gulliver (2021, p. 42) „problems that do not have complete, technical solutions because they involve competing underlying values and interests which often present paradoxes that require tough choices between opposing ideas“ that builds on Rittel and Webber‘s (1973) original conception.

From a design perspective, this wickedness arises because educational AI systems must satisfy multiple, partially conflicting objectives that cannot be simultaneously maximised. Optimising for efficiency risks undermining effective educational processes by reducing opportunities for active sense-making and in-depth reasoning (Hoffman & Schraw, 2010). At the same time, purely affectively neutral systems that ignore learners’ emotional experiences fail to acknowledge the relational and motivational dimensions of learning, which are central to engagement and persistence (Jennings & Greenberg, 2009; Roorda et al., 2011). Compassionate educational AI thus cannot be reduced to either emotional responsiveness or instructional efficiency without incurring significant pedagogical costs.

This challenge is compounded by the ambiguity of learner signals in educational settings. Observable indicators such as hesitation, inattention, venting of emotions, frustration, or repeated errors may reflect productive cognitive conflict (Limón, 2001), temporary dips in interest (Schiefele, 1991), or genuine emotional distress (Lin & Yusoff, 2013). These states are pedagogically distinct, yet difficult to disentangle algorithmically. Responding compassionately to all forms of difficulty in the same way, by providing reassurance or direct answers, risks conflating learning-relevant struggle with harm, leading to systematic over-intervention. As a result, compassionate educational AI must continuously navigate the question of when not to help, a decision that is inherently normative, context-dependent, and resistant to purely data-driven resolution.

Existing design paradigms struggle to address this problem adequately. Engagement-optimisation logics common in digital platforms prioritise responsiveness, emotional validation, and sustained interaction, but have been shown to foster dependency and misalignment in human-AI relationships, particularly when systems simulate empathy or care (Bender et al., 2021; Ciriello et al., 2025). Recent work on AI companions underscores that simulated emotional attunement can introduce risks of dependency, manipulation, and accountability failure. Risks that are amplified in educational settings where minors are central stakeholders (Nature Machine Intelligence 2023). Conversely, affectively neutral instructional systems neglect the relational infrastructure of education and risk alienating learners, especially in high-stakes or emotionally demanding learning contexts.

Taken together, these dynamics position compassionate educational AI as a paradigmatic wicked design problem. There is no stable configuration that simultaneously maximises emotional comfort, learner autonomy, and efficient learning (e.g. through cognitive effort). Addressing compassion in educational AI therefore requires moving beyond feature-level decisions toward an explicit engagement with trade-offs. The sections that follow build on this diagnosis by unpacking the central design trade-offs involved and by outlining a vulnerability-aware conception of compassion that can be operationalised.

## 4.1. Design trade-offs between compassionate AI and effective learning.

An overly “compassionate” AI tutor might be inclined to remove difficulties to spare the learner frustration, yet research in cognitive psychology shows that some struggle is essential for durable learning. The desirable difficulties framework demonstrates that conditions of learning which introduce challenges and slow apparent progress can actually enhance long-term retention and transfer (Bjork & Bjork, 2011). In a similar vein, studies on productive failure indicate that allowing students to grapple with problems and even fail initially can deepen their conceptual understanding when guidance is provided afterward (Kapur, 2016). These findings suggest that if an AI is too quick to intervene or simplify tasks out of empathy, it may rob learners of the productive cognitive effort that leads to mastery. At the same time, cognitive load theory warns that excessive challenge can overload working memory and impede learning; optimal learning occurs under moderate levels of difficulty (Nikolaou, 2026). Therefore a compassionate AI must calibrate the difficulty of tasks to ensure students are appropriately challenged (to trigger deeper processing) without overwhelming them, achieving a balance between support and desirable struggle.

Regarding the affective and motivational dimensions, a compassionate AI acts analogously to an empathetic teacher, providing encouragement, understanding, and a psychologically safe learning atmosphere. There is substantial evidence that teacher empathy and emotional support foster positive student emotions, greater engagement, and higher motivation. For example, meta-analytic research consistently finds that positive teacher–student relationships are associated with improved academic, behavioural, and motivational outcomes (Cornelius-White, 2007; Hattie, 2009). Extending this line of work, Li et al. (2022) show in there analysis of data from 285 pre-K–12 teachers of the Network for Educator Effectiveness (Missouri, USA), that positive teacher–student relationships do not merely affect students directly, but are also associated with teachers’ increased use of complex, high-impact teaching practices, including cognitive engagement, problem solving and critical thinking, affective engagement, and instructional monitoring. Empirical studies further demonstrate that such safe and supportive climates reduce stress and encourage perseverance: in one intervention, students attributed their developing resilience in mathematics to a mutually supportive learning context characterised by trust and emotional safety (Thomsen et al., 2025). Likewise, when learners feel understood and supported, their academic self-efficacy and willingness to persist after setbacks tend to increase (Guo et al., 2025).This suggests that affective support and relational quality can indirectly enhance learning effectiveness by enabling more demanding and cognitively activating instruction rather than replacing it. Supportive, caring feedback from an AI tutor could similarly enhance students’ psychological safety, which is essential for risk-taking in learning.

Educational research further suggests that compassionate support follows a dosage logic. High levels of continuous support can undermine learners’ coping skills and autonomy, particularly when assistance replaces opportunities for self-regulation and problem-solving (Hoferichter et al., 2022). Effective support therefore requires contingent scaffolding and gradual fading, with responsibility transferred back to the learner as soon as feasible (Koeppen et al., 2025). Research on teacher support illustrates this nuance: at an individual level, emotional support is associated with lower student helplessness and better coping, but at the class level, too much teacher-driven support can coincide with lower student coping skills development (Hoferichter et al., 2022). Moreover, a recent review of teacher empathy found that empathy alone does not automatically translate into effective teaching or learning gains unless coupled with skilled support strategies (Aldrup et al., 2022). These findings complicate the affective trade-off: while a compassionate AI can boost motivation and create a comforting learning environment (thereby preventing discouragement and fostering confidence), it must be careful not to coddle students into dependency.

The metacognitive and social dimensions reveal further trade-offs when introducing a compassionate AI tutor. An important goal of education is to develop learners’ ability to self-regulate – to plan, monitor, and adjust their learning strategies independently. If an AI tutor is too compassionate in the sense of constantly guiding the student or immediately supplying hints, students might become passive, relying on the AI for direction at the expense of their own metacognitive growth. While timely scaffolding can help in the moment, over-scaffolding may undermine students’ sense of agency in learning. Educational research emphasizes that giving students some control over their learning process (choosing tasks, attempting solutions, reflecting on errors) is linked to greater agency, intrinsic motivation, and self-regulation skills (Deci & Ryan, 2000; Reeve, 2013).

## 4.2. Compassion as a designable system property: A vulnerability-aware compassionate AI design logic

To address the trade-offs above, it is essential to reconceptualize compassion not as responsiveness to *any* display of difficulty, but as a designable system property that foregrounds contextual vulnerability and normative constraints on assistance. In educational settings, a vulnerability-aware design logic thus implies that compassionate support should be calibrated, selective, and aligned with pedagogical goals.

Therefore, we propose that a vulnerability-aware design logic should emphasise four aspects of compassionate support:

1) contextual relevance, distinguishing between cognitive struggle and harmful distress
2) individual pre-conditions, such as earlier reactions to errors,
3) constraint, where support is provided only when it aligns with long-term learning goals

4) escalation governance, where human educators retain authority over boundary-crossing decisions.

This perspective positions compassion as a structural principle that shapes when and how assistance is offered or withheld. Rather than being a constant affective presence, compassion becomes a normative filter that shapes AI behaviour in service of deep learning and ethical accountability within educational systems.

## 4.3. Multi-Agent AI as a Compassionate System Architecture

Recognising compassion as a system-level property has direct implications for AI architecture. Single-agent conversational models conflate pedagogical guidance, affective responsiveness, and interaction management into a unified behavioural policy. This model of all-for-one-instruction would make it difficult to differentiate between cognitive challenge and emotional support. One could assume that such a model would often default to the “path of least resistance” delivering help that feels immediate and reassuring but undermines learning depth.

By contrast, multi-agent architectures allow a functional separation of concerns that can support a vulnerability-aware compassionate design logic, as they form an ecosystem of agents that can provide coordinated responses (Gopal et al., 2025). Distinct agents can be specialised for: (a) pedagogical diagnosis and challenge, prioritising cognitive effort and scaffolding; (b) affect signaling, monitoring emotional risk without automatically generating reassuring responses; and (c) governance or orchestration, which adjudicates between competing signals and enforces pedagogically grounded constraints (e.g., graduated hinting, delayed feedback).

Importantly, multi-agent designs can also better align with institutional structures of education. They allow for human-in-the-loop escalation when affective or ethical thresholds are crossed, preserving teacher authority and professional responsibility while enabling AI to operate within defined pedagogical boundaries.

Based on the outlined aspects, we propose the following design for compassionate multi-agent AI systems in education:

**Figure 1**

*A governance-oriented multi-agent framework for compassionate restraint in educational AI*

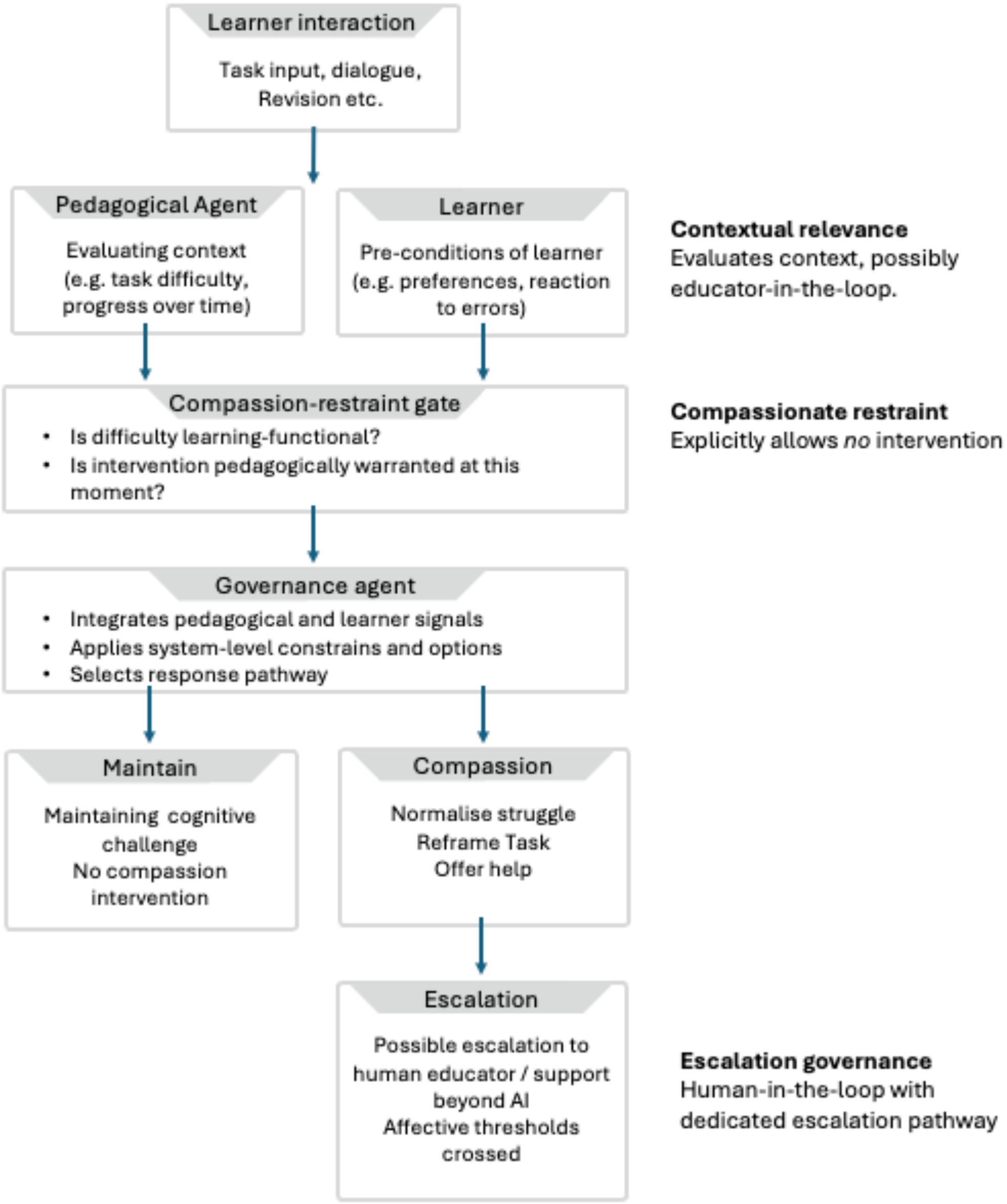

An exemplary implementation of the proposed framework is illustrated in Figure A1 in the appendix, using n8n, an open-source, low-code workflow automation environment that allows the orchestration of modular processes and conditional logic.

# 5. Discussion

Addressing RQ1, our findings clarify how compassion is understood in the educational domain and how it differs from neighbouring concepts such as empathy and care. Across conceptual analysis and learner accounts, compassion emerges not as affective resonance (empathy) nor as sustained relational commitment (care), but as a situational, action-oriented orientation toward perceived need or vulnerability. In educational contexts, compassion is thus understood as episodic, conditional, and inherently bounded—triggered by moments of uncertainty, struggle, or distress, and oriented toward alleviating immediate difficulty without displacing learners’ epistemic agency or long-term pedagogical goals.

Building on this conceptual clarification, the findings addressing RQ2 illuminate how learners themselves articulate expectations, boundaries, and reservations regarding compassionate AI interaction. Students’ accounts reveal that compassionate behaviour by AI systems is perceived as appropriate only under specific conditions, such as uncertainty, stress, or perceived vulnerability, while being explicitly rejected in routine, efficiency-oriented, or purely informational contexts. Importantly, learners do not merely express preferences for or against compassionate interaction. Rather, they actively delineate where such interaction becomes intrusive, inefficient, or potentially manipulative. Consequently, the central question is no longer whether AI systems should be compassionate, but how compassionate behaviour can be selectively enabled, limited, or withheld within complex sociotechnical arrangements.

From an Information Systems perspective, this shift opens RQ3 and directs attention toward the design considerations required to govern compassionate AI behaviour. This paper advances the theory by reconceptualising compassionate AI not as a design feature or normative add-on, but as a fundamentally wicked sociotechnical problem. Our findings demonstrate that compassion in human–AI interaction resists universal implementation, or straightforward optimisation. Viewing compassionate AI as a wicked problem also has important implications for system design. In particular, it calls into question monolithic conversational agents guided by a single instruction that are expected to simultaneously deliver instrumental support, emotional sensitivity, and ethical judgment. Our analysis points instead toward architectural differentiation, most critically, the findings challenge the widespread assumption that ethical or human-centred AI should default toward greater emotional expressiveness.

To account for this tension, we introduce the notion of a compassion-restraint gate as a core design principle, foregrounding the question of when compassion should be withheld. The compassion-restraint gate represents a normative decision mechanism that conditions compassionate responses on contextual cues and user states, evaluated by a separate agent, thereby preventing overreach in situations where emotional engagement is neither wanted nor appropriate. From an ISR standpoint, this shifts the focus from affective amplification to interactional judgment and restraint, positioning compassionate quality as an emergent property of selective system behaviour rather than maximal responsiveness.

Taken together, these insights contribute to ongoing debates in ISR on human-centred AI by reframing compassion as a situated, conditional, and bounded orientation within sociotechnical systems. Our study suggests that appropriate compassionate AI design does not necessarily entail making systems more human-like, empathetic, or emotionally expressive. Instead, quality may arise precisely from the system’s capacity to recognise when not to intervene affectively.

Several boundary conditions should be acknowledged. The findings are grounded in a sample of university students interacting with educational AI systems in relatively low-stakes contexts. Compassion may take on different meanings and legitimacy in domains such as healthcare, counselling, or social care, where vulnerability is more persistent and institutionalised. At the same time, these boundary conditions are theoretically productive: they underscore that compassion is not a domain-general system property but a context-dependent interactional norm. Future research could examine how compassion-restraint mechanisms operate across domains with differing risk profiles, or how users’ expectations of compassionate behaviour evolve over time and repeated interactions. More broadly, this work invites ISR scholars to further investigate how architectural choices and interactional boundaries can be leveraged to govern normative tensions in increasingly autonomous and socially embedded AI systems.

## Bibliography:

Amin, M. M., & Schuller, B. W. (2024). *On Prompt Sensitivity of ChatGPT in Affective Computing* (No. arXiv:2403.14006). arXiv. http://arxiv.org/abs/2403.14006

Bastani, H., Bastani, O., Sungu, A., Ge, H., Kabakcı, Ö., & Mariman, R. (2024). Generative AI Can Harm Learning. *The Wharton School Research Paper*. https://doi.org/10.2139/ssrn.4895486

Bauer, E., Greiff, S., Graesser, A. C., Scheiter, K., & Sailer, M. (2025). Looking Beyond the Hype: Understanding the Effects of AI on Learning. *Educational Psychology Review*.

Benbya, H., Davenport, T. H., & Pachidi, S. (2020). Artificial Intelligence in Organizations: Current State and Future Opportunities. *SSRN Electronic Journal*. https://doi.org/10.2139/ssrn.3741983

Benbya, H., Deakin University, Melbourne, Australia, Pachidi, S., Cambridge JudgeBusiness School, University of Cambridge, United Kingdom, Jarvenpaa, S. L., & McCombs School of Business, University of Texas at Austin, U.S.A. (2021). Special Issue Editorial: Artificial Intelligence in Organizations: Implications for Information Systems Research. *Journal of the Association for Information Systems*, *22*(2), 281–303. https://doi.org/10.17705/1jais.00662

Berente, N., Gu, B., Recker, J., & Santhanam, R. (2021). Managing Artificial Intelligence. *Management Information Systems Quarterly*, *45*(3), 1433–1450. https://doi.org/10.25300/MISQ/2021/16274

Bischof-Köhler, D. (2009). *Empathie, Mitgefühl und Grausamkeit Und wie sie zusammenhängen*.

Blum, R. W., McNeely, C., & Nonnemaker, J. (2002). Vulnerability, risk, and protection. *Journal of Adolescent Health*, *31*(1), 28–39. https://doi.org/10.1016/S1054-139X(02)00411-1

Buzzelli, C., & Johnston, B. (2001). Authority, power, and morality in classroom discourse. *Teaching and Teacher Education*, *17*(8), 873–884. https://doi.org/10.1016/S0742-051X(01)00037-3

Chatterjee, S., Chakraborty, S., Fulk, H. K., & Sarker, S. (2021). Building a compassionate workplace using information technology: Considerations for information systems research. *International Journal of Information Management*, *56*, 102261. https://doi.org/10.1016/j.ijinfomgt.2020.102261

Chory, R. M., & Offstein, E. H. (2017). “Your Professor Will Know You as a Person”: Evaluating and Rethinking the Relational Boundaries Between Faculty and Students. *Journal of Management Education*, *41*(1), 9–38. https://doi.org/10.1177/1052562916647986

Ciriello, R. F., Chen, A. Y., & Rubinsztein, Z. A. (2025). Compassionate AI Design, Governance, and Use. *IEEE Transactions on Technology and Society*, *6*(3), 270–275. https://doi.org/10.1109/TTS.2025.3538125

Cuff, B. M. P., Brown, S. J., Taylor, L., & Howat, D. J. (2016). Empathy: A Review of the Concept. *Emotion Review*, *8*(2), 144–153. https://doi.org/10.1177/1754073914558466

De Freitas, J., Oguz-Uguralp, Z., & Kaan-Uguralp, A. (2025). *Emotional Manipulation by AI Companions* (No. arXiv:2508.19258). arXiv. https://doi.org/10.48550/arXiv.2508.19258

Degen, P.-B., & Asanov, I. (2025). *Beyond Automation: Socratic AI, Epistemic Agency, and the Implications of the Emergence of Orchestrated Multi-Agent Learning Architectures* (No. arXiv:2508.05116). arXiv. https://doi.org/10.48550/arXiv.2508.05116

Drucker, P. F. (1967). *The Effective Executive*. Harper & Row. https://doi.org/10.4324/9780080549354

Eldor, L., & Shoshani, A. (2016). Caring relationships in school staff: Exploring the link between compassion and teacher work engagement. *Teaching and Teacher Education*, *59*, 126–136. https://doi.org/10.1016/j.tate.2016.06.001

Nature Machine Intelligence (2025). Emotional risks of AI companions demand attention. *Nature Machine Intelligence*, *7*(7), 981–982. https://doi.org/10.1038/s42256-025-01093-9

Faraj, S., Pachidi, S., & Sayegh, K. (2018). Working and organizing in the age of the learning algorithm. *Information and Organization*, *28*(1), 62–70. https://doi.org/10.1016/j.infoandorg.2018.02.005

Figley, C. R. (2002). Compassion fatigue: Psychotherapists’ chronic lack of self care. *Journal of Clinical Psychology*, *58*(11), 1433–1441. https://doi.org/10.1002/jclp.10090

Frenzel, A. C., Pekrun, R., Goetz, T., Daniels, L. M., Durksen, T. L., Becker-Kurz, B., & Klassen, R. M. (2016). Measuring Teachers’ enjoyment, anger, and anxiety: The Teacher Emotions Scales (TES). *Contemporary Educational Psychology*, *46*, 148–163. https://doi.org/10.1016/j.cedpsych.2016.05.003

Gilbert, P. (2019). Explorations into the nature and function of compassion. *Current Opinion in Psychology*, *28*, 108–114. https://doi.org/10.1016/j.copsyc.2018.12.002

Goodman, J. F., & Lesnick, H. (2001). *The moral stake in education: Contested premises and practices*. Longman.

Gopal, R. D., Li, J., Riemer, K., Sarker, S., Singh, P. V., Susarla, A., Bichler, M., & Thatcher, J. B. (2025). Inventing with Machines: Generative AI and the Evolving Landscape of IS Research. *Information Systems Research*, *36*(4), 1949–1967. https://doi.org/10.1287/isre.2025.editorial.v36.n4

Hargreaves, A. (2000). Mixed emotions: Teachers’ perceptions of their interactions with students. *Teaching and Teacher Education*, *16*(8), 811–826. https://doi.org/10.1016/S0742-051X(00)00028-7

Hau, J. L., & Yusoff, M. S. B. (2013). Psychological Distress, Sources of Stress and Coping Strategy in High School Students. *International Medical Journal*, *20*(6), 1–6.

Hegseth, W. M. (2024). Teaching and Learning for Mutual Respect: A Framework for Disrupting Pervasive Power Asymmetries. *Educational Researcher*, *53*(3), 175–183. https://doi.org/10.3102/0013189X241227445

Hoffman, B., & Schraw, G. (2010). Conceptions of Efficiency: Applications in Learning and Problem Solving. *Educational Psychologist*, *45*(1), 1–14. https://doi.org/10.1080/00461520903213618

Holmes, W., Bialik, M., & Fadel, C. (2019). Artificial intelligence in education. In C. Stückelberger & P. Duggal (Eds), *Data ethics: Building trust: How digital technologies can serve humanity* (pp. 621–653). Globethics Publications. https://doi.org/10.58863/20.500.12424/4276068

Jazaieri, H. (2018). Compassionate education from preschool to graduate school: Bringing a culture of compassion into the classroom. *Journal of Research in Innovative Teaching & Learning*, *11*(1), 22–66. https://doi.org/10.1108/JRIT-08-2017-0017

Jennings, P. A., & Greenberg, M. T. (2009). The Prosocial Classroom: Teacher Social and Emotional Competence in Relation to Student and Classroom Outcomes. *Review of Educational Research*, *79*(1), 491–525. https://doi.org/10.3102/0034654308325693

Johnes, J., Portela, M., & Thanassoulis, E. (2017). Efficiency in education. *Journal of the Operational Research Society*, *68*(4), 331–338. https://doi.org/10.1057/s41274-016-0109-z

Johnston, J., & Gulliver, R. (2021). *Public interest communication*. The University of Queensland. https://doi.org/10.14264/316efde

Kellogg, K. C., Valentine, M. A., & Christin, A. (2020). Algorithms at Work: The New Contested Terrain of Control. *Academy of Management Annals*. https://doi.org/10.5465/annals.2018.0174

Körner, J. (1998). Einfühlung: Über Empathie. *Forum Der Psychoanalyse*, *14*(1), 1–17. https://doi.org/10.1007/s004510050001

Kuckartz, U. (2018). Qualitative Inhaltsanalyse. Methoden, Praxis, Computerunterstützung (4., überarbeitete Aufl). Beltz.

Labadze, L., Grigolia, M., & Machaidze, L. (2023). Role of AI chatbots in education: Systematic literature review. *International Journal of Educational Technology in Higher Education*, *20*(1), 56. https://doi.org/10.1186/s41239-023-00426-1

Langer, M., König, C. J., Back, C., & Hemsing, V. (2023). Trust in Artificial Intelligence: Comparing Trust Processes Between Human and Automated Trustees in Light of Unfair Bias. *Journal of Business and Psychology*, *38*(3), 493–508. https://doi.org/10.1007/s10869-022-09829-9

Lavy, S., & Naama-Ghanayim, E. (2020). Why care about caring? Linking teachers’ caring and sense of meaning at work with students’ self-esteem, well-being, and school engagement. *Teaching and Teacher Education*, *91*, 103046. https://doi.org/10.1016/j.tate.2020.103046

Lebovitz, S., Levina, N., & Lifshitz-Assaf, H. (2021). Is AI Ground Truth Really True? The Dangers of Training and Evaluating AI Tools Based on Experts’ Know-What. *Management Information Systems Quarterly*, *45*(3), 1501–1526. https://doi.org/10.25300/MISQ/2021/16564

Li, B., Tan, Y. L., Wang, C., & Lowell, V. (2025). Two years of innovation: A systematic review of empirical generative AI research in language learning and teaching. *Computers and Education: Artificial Intelligence*, *9*, 100445. https://doi.org/10.1016/j.caeai.2025.100445

Li, X., Bergin, C., & Olsen, A. A. (2022). Positive teacher-student relationships may lead to better teaching. *Learning and Instruction*, *80*, 101581. https://doi.org/10.1016/j.learninstruc.2022.101581

Lieberman, J. (2009). Reinventing teacher professional norms and identities: The role of lesson study and learning communities. *Professional Development in Education*, *35*(1), 83–99. https://doi.org/10.1080/13674580802264688

Limón, M. (2001). On the cognitive conflict as an instructional strategy for conceptual change: A critical appraisal. *Learning and Instruction*, *11*(4), 357–380. https://doi.org/10.1016/S0959-4752(00)00037-2

Ma, W., Ma, W., Hu, Y., & Bi, X. (2025). The who, why, and how of ai-based chatbots for learning and teaching in higher education: A systematic review. *Education and Information Technologies*, *30*(6), 7781–7805. https://doi.org/10.1007/s10639-024-13128-6

Ng, D. T. K., Lee, M., Tan, R. J. Y., Hu, X., Downie, J. S., & Chu, S. K. W. (2023). A review of AI teaching and learning from 2000 to 2020. *Education and Information Technologies*, *28*(7), 8445–8501. https://doi.org/10.1007/s10639-022-11491-w

Noddings, N. (1988). An Ethic of Caring and Its Implications for Instructional Arrangements. *American Journal of Education*, *96*(2), 215–230. https://doi.org/10.1086/443894

Noddings, N. (1995). Teaching Themes of Care. *The Phi Delta Kappan*, *76*(9), 675–679.

Noddings, N. (2015). *The Challenge to Care in Schools*. Teachers College Press.

Nussbaum, M. (1996). Compassion: The Basic Social Emotion. *Social Philosophy and Policy*, *13*(1), 27–58. https://doi.org/10.1017/S0265052500001515

Oberg, G., Macmahon, S., & Carroll, A. (2025). Assessing the interplay: Teacher efficacy, compassion fatigue, and educator well-being in Australia. *The Australian Educational Researcher*, *52*(2), 1105–1131. https://doi.org/10.1007/s13384-024-00755-8

Orlikowski, W. J. (2007). Sociomaterial Practices: Exploring Technology at Work. *Organization Studies*, *28*(9), 1435–1448. https://doi.org/10.1177/0170840607081138

O’Toole, C., & Dobutowitsch, M. (2022). The Courage to Care: Teacher Compassion Predicts More Positive Attitudes Toward Trauma-Informed Practice. *Journal of Child & Adolescent Trauma*, *16*(1), 123–133. https://doi.org/10.1007/s40653-022-00486-x

Pace, J. L., & Hemmings, A. (2007). Understanding Authority in Classrooms: A Review of Theory, Ideology, and Research. *Review of Educational Research*, *77*(1), 4–27. https://doi.org/10.3102/003465430298489

Pianta, R. C. (2025). Teacher–Student Relationships Are a Developmental Context. In S. Kanazawa (Ed.), *Genes, Environments, and Differential Susceptibility: Current Topics in Evolutionary Developmental Psychology* (pp. 155–175). Cambridge University Press. https://doi.org/10.1017/9781009363914.011

Potvin, A. S., Penuel, W. R., Dimidjian, S., & Jinpa, T. (2023). Cultivating Skillful Means of Care in Schools Through Compassion Practice and Individual and Joint Inquiry. *Mindfulness*, *14*(10), 2499–2515. https://doi.org/10.1007/s12671-022-01867-x

Potvin, A. S., Teeters, L. P., Penuel, W. R., & Potvin, A. (2021). Designing for Compassion in Schools: A Humanizing Approach to Co-Design. In E. de Vries, Y. Hod, & J. Ahn (Eds), *Proceedings of the 15th International Conference of the Learning Sciences—ICLS 2021* (pp. 131–138).

Rai, A., Constantinides, P., & Sarker, S. (2019). Next-Generation Digital Platforms: Toward Human–AI Hybrids. *MIS Quarterly*, *43*(1), iii–ix.

Raman, R., & McClelland, L. (2019). Bringing compassion into information systems research: A research agenda and call to action. *Journal of Information Technology*, *34*(1), 2–21. https://doi.org/10.1177/0268396218815989

Rekus, J. (2000). Compassion als pädagogisches Projekt – Abgrenzung und Begründung. *Engagement. Zeitschrift für Erziehung und Schule*, *2*, 95–102.

Rittel, H. W. J., & Webber, M. M. (1973). Dilemmas in a general theory of planning. *Policy Sciences*, *4*(2), 155–169. https://doi.org/10.1007/BF01405730

Rittelmeyer, C. (2000). Gute und schlechte Lehrerinnen und Lehrer. Erfahrungen von Studierenden und Vorschläge zur Weiterbildung. *Die Deutsche Schule*, *92*(2), 158–167. https://doi.org/10.25656/01:27604

Roemmich, K., Schaub, F., & Andalibi, N. (2023). Emotion AI at Work: Implications for Workplace Surveillance, Emotional Labor, and Emotional Privacy. *Proceedings of the 2023 CHI Conference on Human Factors in Computing Systems*, 1–20. https://doi.org/10.1145/3544548.3580950

Roorda, D. L., Koomen, H. M. Y., Spilt, J. L., & Oort, F. J. (2011). The Influence of Affective Teacher–Student Relationships on Students’ School Engagement and Achievement: A Meta-Analytic Approach. *Review of Educational Research*, *81*(4), 493–529. https://doi.org/10.3102/0034654311421793

Sachs, J. (2003). Teacher Professional Standards: Controlling or developing teaching? *Teachers and Teaching*, *9*(2), 175–186. https://doi.org/10.1080/13540600309373

Schwimmer, M., & Maxwell, B. (2017). Codes of ethics and teachers’ professional autonomy. *Ethics and Education*, *12*(2), 141–152. https://doi.org/10.1080/17449642.2017.1287495

Shah, S., Samson-Ledger, B., Elliott, C., Benson, L., Compton, M., & Lindner, R. (2025). Caring and compassionate pedagogies. *Journal of Learning Development in Higher Education*, *35*. https://doi.org/10.47408/jldhe.vi35.1568

Shukla, P., Bui, P., Levy, S. S., Kowalski, M., Baigelenov, A., & Parsons, P. (2025). De-skilling, Cognitive Offloading, and Misplaced Responsibilities: Potential Ironies of AI-Assisted Design. *Proceedings of the Extended Abstracts of the CHI Conference on Human Factors in Computing Systems*, 1–7. https://doi.org/10.1145/3706599.3719931

Sinclair, S., Norris, J. M., McConnell, S. J., Chochinov, H. M., Hack, T. F., Hagen, N. A., McClement, S., & Bouchal, S. R. (2016). Compassion: A scoping review of the healthcare literature. *BMC Palliative Care*, *15*(1), 6. https://doi.org/10.1186/s12904-016-0080-0

Singer, T., & Klimecki, O. M. (2014). Empathy and compassion. *Current Biology*, *24*(18), R875–R878. https://doi.org/10.1016/j.cub.2014.06.054

Solomon, R. C. (1998). The Moral Psychology of Business: Care and Compassion in the Corporation. *Business Ethics Quarterly*, *8*(3), 515–533. https://doi.org/10.2307/3857435

Stamm, B. H. (2002). Measuring Compassion Satisfaction as Well as Fatigue: Developmental History of the Compassion Satisfaction and Fatigue Test *. In *Treating Compassion Fatigue*. Routledge.

Stark, L., & Hoey, J. (2021). The Ethics of Emotion in Artificial Intelligence Systems. *Proceedings of the 2021 ACM Conference on Fairness, Accountability, and Transparency*, 782–793. https://doi.org/10.1145/3442188.3445939

Steutel, J., & Spiecker, B. (2000). Authority in Educational Relationships. *Journal of Moral Education*, *29*(3), 323–337. https://doi.org/10.1080/03057240050137373

Sutton, R. E., Mudrey-Camino, R., & Knight, C. C. (2009). Teachers’ Emotion Regulation and Classroom Management. *Theory Into Practice*, *48*(2), 130–137. https://doi.org/10.1080/00405840902776418

Torres-Gastelú, C. A., Lagunes-Domínguez, A., Lagunes-Domínguez, P., & Nava-Dominguez, B. J. (2025). Artificial Intelligence in Higher Education: A Systematic Review of Student Impact. In C. S. G. González, A. I. Moro, J. C. I. Moro, J. G. Pérez, A. C. Rusu, & S. Cano (Eds), *Virtual Campuses and Smart E-Learning Environments* (pp. 58–65). Springer Nature. https://doi.org/10.1007/978-981-95-4689-3_6

Wang, S., Fang, R., He, Z., Song, S., & Li, Y. (2025). *Emotional Support with LLM-based Empathetic Dialogue Generation* (Version 2). arXiv. https://doi.org/10.48550/ARXIV.2507.12820

Wentzel, K. R. (2012). Teacher-Student Relationships and Adolescent Competence at School. In T. Wubbels, P. den Brok, J. van Tartwijk, & J. Levy (Eds), *Interpersonal Relationships in Education: An Overview of Contemporary Research* (pp. 19–35). SensePublishers. https://doi.org/10.1007/978-94-6091-939-8_2

Williamson, S. M., & Prybutok, V. (2024). The Era of Artificial Intelligence Deception: Unraveling the Complexities of False Realities and Emerging Threats of Misinformation. *Information*, *15*(6), 299. https://doi.org/10.3390/info15060299

Wink, M. N., LaRusso, M. D., & Smith, R. L. (2021). Teacher empathy and students with problem behaviors: Examining teachers’ perceptions, responses, relationships, and burnout. *Psychology in the Schools*, *58*(8), 1575–1596. https://doi.org/10.1002/pits.22516

Wispé, L. (1986). The distinction between sympathy and empathy: To call forth a concept, a word is needed. *Journal of Personality and Social Psychology*, *50*(2), 314–321. https://doi.org/10.1037/0022-3514.50.2.314

Worline, M., & Dutton, J. E. (2017). *Awakening Compassion at Work: The Quiet Power That Elevates People and Organizations*. Berrett-Koehler Publishers.

Yavuz, H. M., Colasante, T., Galarneau, E., & Malti, T. (2024). Empathy, sympathy, and emotion regulation: A meta-analytic review. *Psychological Bulletin*, *150*(1), 27–44. https://doi.org/10.1037/bul0000426

# Appendix

## Table A1

*Students’ Conceptions of Compassionate Human–AI Interaction: Categories and Verbatim Anchor Quotations*

| Main category | Subcategory | Short description | Verbatim anchor quote (German) | English translation |
| --- | --- | --- | --- | --- |
| HK1 Understanding of compassionate interaction | Sensitive and respectful handling | Compassion as careful, non-devaluing treatment of personal statements | „Dass das von mir kommunizierte sensibel behandelt wird. Also meine Aussagen und Meinungen nicht runtergemacht werden“ (98MP7, CompAI3) | “That what I communicate is handled sensitively. That is, my statements and opinions are not put down.” |
| | Consideration of emotions | Explicit reference to acknowledging emotions in responses | „Mitfühlende Kommunikation ist für mich das Interesse einer anderen Person bei ihren Antworten meine Gefühle zu berücksichtigen.“ (05YD6, CompAI3) | “For me, compassionate communication is the interest of another person in taking my feelings into account in their responses.” |
| | Direct personal address | Concise, personal communication style | „Direkte Ansprache.“ (03KR6, CompAI3) | “Direct address.” |
| | Fairness / non-exploitation | Protection against exploiting lack of knowledge | „Dass die KI das eigene Unwissen nicht ausnutzt.“ (04KR7, CompAI3) | “That the AI does not exploit one’s own lack of knowledge.” |
| HK2 Contexts requiring compassionate interaction | Personal problems | Compassion needed in emotionally sensitive or private situations | „Bei Hilfe bei persönlichen Problemen oder vlt. kritischen bzw. sensiblen E-Mails.“ (98MP7, CompAI4) | “When helping with personal problems or possibly critical or sensitive emails.” |
| | Personal beliefs and relationships | Compassion linked to interpersonal and value-laden issues | „Bei persönlichen Fragestellungen wie den eigenen Überzeugungen oder bei Fragen zum Umgang mit anderen Individuen“(05YD6, CompAI4) | “For personal questions such as one’s own beliefs or questions about how to deal with other individuals.” |
| | Vulnerable groups | Compassion particularly relevant for vulnerable users | „Vorallem wichtig bei Personengruppen, die nicht in der Lage sind einzuschätzen, dass die Interaktion mit einem Chatbot nicht vergleichbar mit einer echten Person ist.“ (03MM5, CompAI4) | “Especially important for groups of people who are not able to assess that interacting with a chatbot is not comparable to a real person.” |
| HK3 Contexts not requiring compassionate interaction | Factual information | No compassion needed for purely factual tasks | „Bei der Beantwortung von Sachfragen. Bei der Erstellung von Listen.“ (98MP7, CompAI5) | “When answering factual questions. When creating lists.” |
| | Academic tasks | Instrumental view of chatbots in academic contexts | „Bei akademischen Fragestellungen benötige ich keine mitfühlende Interaktion.“ (05YD6, CompAI5) | “For academic questions, I do not need compassionate interaction.” |
| | Rational / technical tasks | Compassion rejected for calculative or binary questions | „Ja nein Fragen. Berechnungen. Rationale Fragen“ (04KR7, CompAI5) | “Yes–no questions. Calculations. Rational questions.” |
| HK4 Design expectations | Needs-oriented adaptation | Compassion as responsiveness to user needs | „Der Chatbot sollte auf meine Bedürfnisse eingehen.“ (98MP7, CompAI6) | “The chatbot should respond to my needs.” |
| | Validation with critique | Balance of affirmation and constructive criticism | „Der ChatBot gibt mir Zustimmungen in meinen Antworten und hebt diese hervor. Des Weiteren sollte der ChatBot bei jeder Antwort begründete Kritik üben.“ (05YD6, CompAI6) | “The chatbot gives me affirmations in my responses and highlights them. Furthermore, the chatbot should provide reasoned criticism with every response.” |
| | Friendly interaction style | Informality and emojis as signals of warmth | „Ich finde es immer nett, wenn er Emojis benutzt.“ (03KR6, CompAI6) | “I always find it nice when it uses emojis.” |
| | Rejection of compassionate design | Explicit rejection of compassion in chatbots | „Überhaupt nicht. Komplett unnötig. Rede mit einem Menschen wenn du Mitgefühl willst.“ (00EC10, CompAI6) | “Not at all. Completely unnecessary. Talk to a human if you want compassion.” |
| HK5 Attribution of compassionate capability | Simulated compassion | Compassion perceived as experiential effect, not genuine emotion | „Im Sinne von sie können mitfühlend wirken und einem das Gefühl geben.“(98MP7, CompAI7[comment]) | “In the sense that they can appear compassionate and give one that feeling.” |
| | Imitation without emotion | Compassion seen as mimicry only | „Sie ahmen es nur nach.“ (05YD6, CompAI7[comment]) | “They merely imitate it.” |
| | Phrase-based encouragement | Compassion attributed to interactional phrasing | „Ich denke, dass das schon möglich ist, da häufig auch Antworten kommen, wo man direkt angesprochen oder ermutigt wird.“ (03KR6, CompAI7[comment]) | “I think that this is possible, since responses often occur in which one is directly addressed or encouraged.” |
| | Standardised compassion | Formulaic compassion without real feeling | „Sie kann schon Standard-Mitfühlende Sätze einbauen, aber sie fühlt nicht.“(04KR7, CompAI7[comment]) | “It can incorporate standard compassionate phrases, but it does not feel.” |
| HK6 Justification logics | Functional reasoning | Functional equivalence regardless of interlocutor | „Im Endeffekt ist es egal, ob man mit einer KI oder per WhatsApp mit jemanden schreibt, insofern die Designs angepasst werden.“ (87RH5, CompAI7) | “Ultimately, it does not matter whether one is communicating with an AI or with someone via WhatsApp, as long as the designs are adapted.” |
| | Ontological limitation | Lack of genuine emotion as decisive boundary | „Keine KI (stand jetzt) kann echte Emotionen empfinden und hat somit kein echtes Mitgefühl.“ (03MM5, CompAI7[comment]) | “No AI (as of now) can experience real emotions and therefore does not have genuine compassion.” |

**Figure A1**

*Illustrative workflow implementing the proposed framework in n8n*

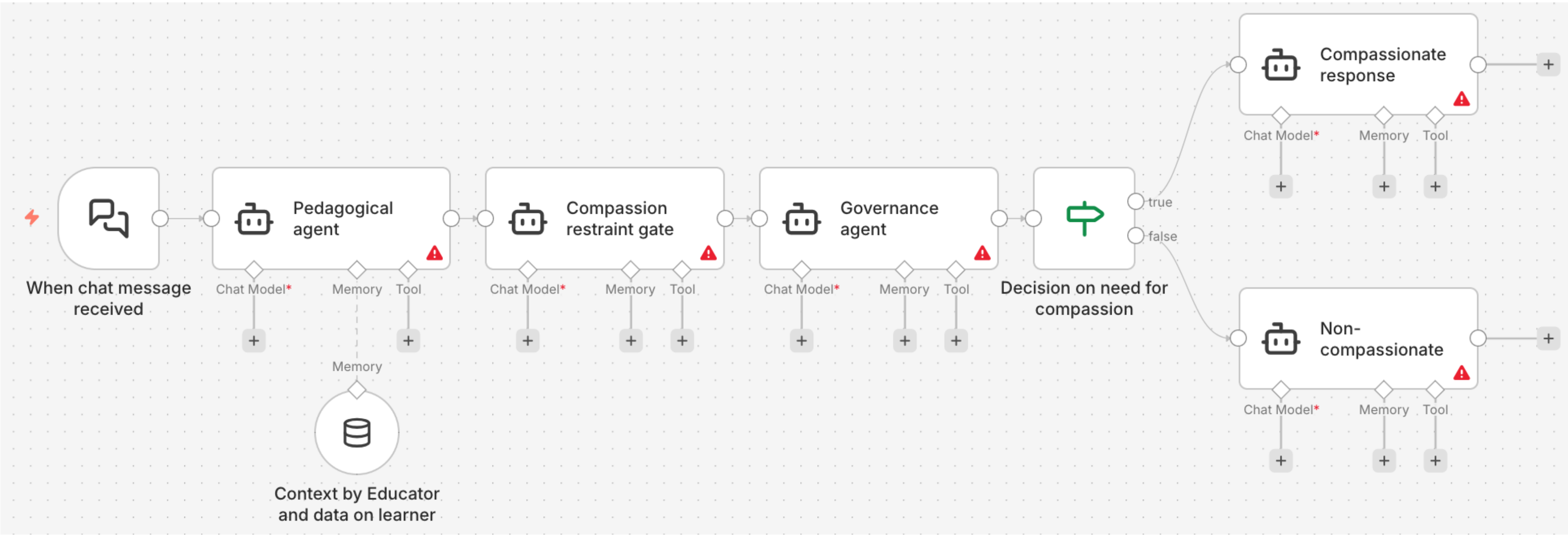